\documentclass[letter]{aa}     % for the letters
\usepackage{graphicx}
\usepackage{txfonts}
\usepackage[colorlinks=true,citecolor=blue]{hyperref}

\usepackage{array}  
\usepackage{booktabs} 
\usepackage{multirow} 
\usepackage{placeins}          
\usepackage{float}
\usepackage[switch]{lineno}

\protected\long\def\revision#1{%
  \begingroup
  \hypersetup{allcolors=red}%
  \color{red}#1%
  \endgroup
}

\renewcommand{\revision}[1]{\textcolor{black}{#1}}

\newcommand{\ii}{{{\rm i}}}

\usepackage{xcolor}
\usepackage{amssymb}
\usepackage{amsmath} 
\usepackage{mathrsfs} 
\usepackage{stmaryrd}
\usepackage{dsfont}
\usepackage[T1]{fontenc}
\usepackage{txfonts}

\usepackage{bm}

\usepackage{capt-of}
\usepackage{mathtools}
\usepackage{empheq}
\usepackage{comment}
\usepackage{natbib,twoopt}
\bibpunct{(}{)}{;}{a}{}{,}            
\makeatletter
  \newcommandtwoopt{\citepads}[3][][]{\href{http://adsabs.harvard.edu/abs/#3}
    {\def\hyper@linkstart##1##2{}
     \let\hyper@linkend\@empty\citepalp[#1][#2]{#3}}}
  \newcommandtwoopt{\citeppads}[3][][]{\href{http://adsabs.harvard.edu/abs/#3}
    {\def\hyper@linkstart##1##2{}
     \let\hyper@linkend\@empty\citepp[#1][#2]{#3}}}
  \newcommandtwoopt{\citeptads}[3][][]{\href{http://adsabs.harvard.edu/abs/#3}
    {\def\hyper@linkstart##1##2{}
     \let\hyper@linkend\@empty\citept[#1][#2]{#3}}}
  \newcommandtwoopt{\citepyearads}[3][][]
    {\href{http://adsabs.harvard.edu/abs/#3}
    {\def\hyper@linkstart##1##2{}
     \let\hyper@linkend\@empty\citepyear[#1][#2]{#3}}}
    \renewcommand*\aa@pageof{, page \thepage{} of \pageref*{LastPage}}
\makeatother

\newcommand{\ManuscriptLastPage}{9}

\makeatletter
\renewcommand*{\aa@pageof}{%
  , page \thepage{} of \ManuscriptLastPage}
\makeatother

\ifdefined\hypersetup
  \hypersetup{hypertexnames=false}
\fi

\begin{document}

   \title{ 
 Tachocline origin of the solar dynamo\\ challenged by Rossby-mode helioseismology}
\author{Suprabha Mukhopadhyay \inst{1} %\thanks{ \email{\href{mailto:mukhopadhyay@mps.mpg.de}{mukhopadhyay@mps.mpg.de}}}
\and Laurent Gizon \inst{1,2,3} \thanks{Corresponding author: \email{\href{mailto:gizon@mps.mpg.de}{gizon@mps.mpg.de}}}
} 
\institute{Max-Planck-Institut f{\"u}r Sonnensystemforschung,
              Justus-von-Liebig-Weg 3, 37077 G{\"o}ttingen, Germany
         \and
         Institut f{\"u}r Astrophysik und Geophysik, Georg-August-Universit{\"a}t G{\"o}ttingen,
         Friedrich-Hund-Platz 1, 37077 G{\"o}ttingen, Germany
          \and Center for Astrophysics and Space Science, NYUAD Research Institute, New York University Abu Dhabi, Abu Dhabi, UAE 
         }
   \date{Received / accepted }
\titlerunning{Rossby-mode helioseismology challenges the tachocline-dynamo paradigm}
\abstract
{The Sun’s global magnetic field is generated by a dynamo, but a fundamental question remains unanswered: where in the solar interior does the dynamo operate? We use  global Rossby modes and their solar-cycle variations  to detect and constrain the Sun's internal magnetic field during solar activity maximum.  After accounting for  the variation in internal rotation  measured by acoustic-mode helioseismology,  we interpret the residual Rossby-mode frequency shifts as due to the effect of a buried toroidal magnetic field. Using a magnetohydrodynamic eigenvalue solver, we test several simplified dynamo models against observations. We find that a kilogauss toroidal magnetic field distributed throughout the bulk of the convection zone at solar maximum is consistent with both Rossby-mode and surface magnetic-field observations. The observations disfavour toroidal fields confined to the tachocline, below \(0.75\,R_\odot\), or confined to the near-surface layers, above \(0.95\,R_\odot\).
 }


   \maketitle

\section{Introduction}
{Where the Sun generates and stores the magnetic field responsible for its activity cycle is a long-standing unsolved problem in solar physics. While the magnetic cycle is readily observed at the surface through sunspots, active regions, and the 11-year reversals of the global field \citep[e.g.][]{Hale1925ApJ, Charbonneau2020LRSP}, its principal component, the dynamo's internal toroidal field  $B_\phi$, is hidden within the solar interior. 
The strength and radial distribution of this field determine how magnetic energy is stored, how flux is transported toward the surface, and how the cycle saturates and reverses \citep[e.g.][]{Parker1955, Brandenburg2005ApJ}. %Locating $B_\phi$ is therefore essential for understanding the solar dynamo.
}

 \begin{figure}
    \centering
\includegraphics[width=0.9\linewidth]{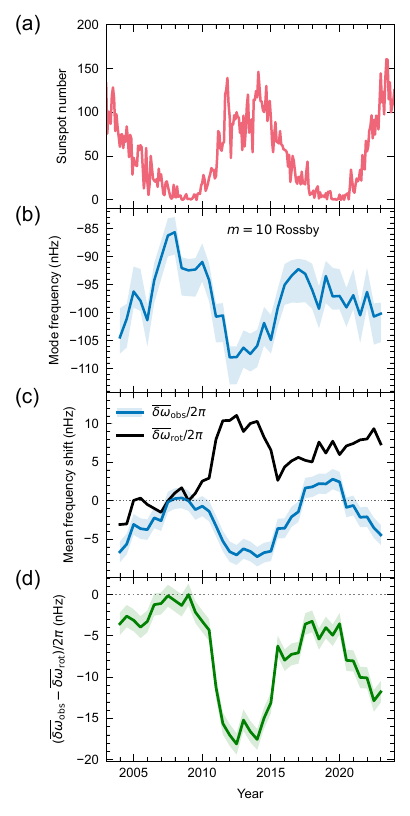}
    \caption{{Observed frequency shifts of solar Rossby modes and contribution from time-varying rotation.} 
    {(a)}
    Time series of monthly sunspot numbers, centred on Solar Cycle 24. 
    {(b)} 
    Temporal variation in the measured frequency ${\omega}_{\rm obs}(t)$ of the $m=10$ equatorial Rossby mode together with $1\sigma$ uncertainties \citep{Lekshmi2026}. By convention, negative frequencies indicate retrograde propagation in the rotating Carrington frame. Mode frequencies are measured at 6-month intervals using a 4-year sliding window. 
    {(c)} 
    {Average over $8 \leq m \leq 16$ of the 
    observed frequency shifts (blue curve, $\overline{\delta\omega}_{\rm obs}(t)$) and the computed frequency shifts due to time-varying rotation (black curve, $\overline{\delta\omega}_{\rm rot}(t)$). 
    All frequency shifts are defined relative to their values in 2009 (quiet Sun).
    }
    {(d)} 
    Residual frequency shift  $\overline{\delta\omega}_{\rm res}(t)= \overline{\delta\omega}_{\rm obs}(t) - \overline{\delta\omega}_{\rm rot}(t)$.
}
    \label{fig:1}
\end{figure}

{ Surface measurements detect only the fraction of magnetic flux that emerges through the photosphere; they do not reveal the much larger subsurface reservoir from which that flux originates 
\citep[e.g.][]{Cameron2018A&A}. Consequently, dynamo models with radically different internal structures can reproduce important features of the surface observations. Some models concentrate the toroidal field in the stable region near the base of the convection zone and the tachocline {\citep[e.g.][]{Parker1993ApJ, choudhuri1995A&A}}, others place it in the near-surface shear layer \citep{ Vasil2024Natur}, and still others distribute it throughout the convection zone {\citep[e.g.][]{Brun2004ApJ, Brandenburg2005ApJ, Strugarek2018ApJ}}. These alternatives represent different mechanisms for field amplification, storage, and transport, but observations have not previously provided a direct means of distinguishing among them.}

{Acoustic-mode helioseismology has mapped the Sun’s internal rotation and structure with high precision, but measuring its internal magnetic field has remained much more difficult. The frequencies of solar  acoustic modes vary with solar activity \citep{Woodard1985Natur}, yet their sensitivity to the magnetic field is limited to the near-surface layers \citep[e.g.][]{  Libbrecht1990Natur, Chaplin2001MNRAS, Lindner2026A&A}.  This limitation has prevented a test of the competing scenarios of the dynamo.}

Magnetic fields are also expected to affect solar
oscillations restored by the Coriolis force \citep{Hide1966}.
\revision{Recently, \citet{Hanasoge2026NatAs} reported evidence for
prograde (slow) magneto-Rossby modes on the Sun.}
Here we focus on the well-established retrograde equatorial
 Rossby modes \citep{Loptien2018NatAs}. These are
large-scale patterns of radial vorticity that are symmetric
about the equator and propagate in longitude. Their approximate
dispersion relation \citep[e.g.,][]{Saio1982ApJ} is
$\omega = -2\Omega_0/(m+1)$ in a frame co-rotating with the
Sun at the equatorial rotation rate
$\Omega_0/2\pi\approx 456$~nHz. For any azimuthal wavenumber
$m>0$, the angular frequency $\omega$ is negative, indicating
retrograde propagation.
Their frequencies and eigenfunctions are shaped by the Sun's
internal differential rotation \citep{Gizon2020A&A, Bekki2022A&A}, which varies with latitude
and depth, with the equator rotating faster than the poles
(Fig.~\ref{fig:A1}a). Of particular interest here is that,
under solar conditions, the kinetic energy density of modes
with $m\gtrsim 8$ peaks at low latitudes near the base of the
convection zone (Fig.~\ref{fig:A2}b).

In this Letter, we investigate whether solar-cycle
variations in the frequencies of Rossby modes 
\citep{Waidele2023ApJ, Lekshmi2026}
can probe the Sun's
dynamo field. Our approach is directly inspired by earlier
searches for signatures of the solar dynamo in the solar-cycle
variations of acoustic-mode frequencies. This approach, based on a comparison of Rossby-mode  frequencies between the active and quiet Sun, has the distinct advantage of requiring neither the identification of new modes of oscillation nor the  interpretation of absolute mode frequencies.

For $8\lesssim m\lesssim 16$, observed Rossby-mode frequencies
$\omega_{\rm obs}(t)$ vary significantly over the solar cycle. For example, the frequency
of the $m=10$ mode decreased by $15\pm4$~nHz between solar
minimum in 2009 and solar maximum in 2014 (Fig.~\ref{fig:1}b).
Following \citet{Lekshmi2026}, we average Rossby-mode frequencies
over $8\leq m\leq 16$ to reduce observational noise and denote
this average by an overbar throughout. The $m$-averaged frequency
shift relative to 2009 (quiet Sun),
$\overline{\delta\omega}_{\rm obs}(t)$, exhibits a clear
solar-cycle dependence, with the largest negative shifts
occurring near solar maximum in 2014 (Fig.~\ref{fig:1}c).

Here we disentangle the contributions of time-varying rotation
and a buried magnetic field to the observed solar-cycle
variations in Rossby-mode frequencies.

\section{Accounting for the solar-cycle variation of rotation}\label{sec:DR}

Because Rossby modes are closely linked to solar rotation, solar-cycle changes in differential rotation must affect mode frequencies \citep{Goddard2020A&A}.
Thanks to p-mode helioseismology, 
the temporal variations in the internal differential rotation are known and manifest as latitudinal bands of faster and slower rotation that persist throughout the convection zone  \citep[e.g.][]{Vorontsov2002, Howe2009LRSP}. 

We calculate the resulting frequency changes, $\delta\omega_{\rm rot}(t)$, using a dedicated MHD eigenvalue solver.
For each azimuthal order $m$, this solver computes the eigenfrequencies of linear oscillations in a differentially rotating solar model to  sub-nHz accuracy (Appendix~\ref{Appendix:solver}). The calculations employ stress-free boundary conditions and include all essential ingredients of the solar interior, including a realistic solar structure model \citep{Christensen-Dalsgaard1996Sci} and turbulence-induced wave damping, following previous studies \citep[e.g.][]{Dey2026A&A, Mukhopadhyay2026A&A}.
The governing equations include the effects of the Lorentz force and magnetic induction.

The background differential rotation profile $\Omega(r, \theta; t)$ is taken from acoustic-mode helioseismology \citep{Larson2018SoPh}. We consider $\Omega(r, \theta; t)$ at 6-month intervals from 2004 to 2023, \revision{averaged over a 4-year sliding window  to  match the measurements of \citet{Lekshmi2026}}. 
Using $\Omega(r, \theta; t)$ and setting the background magnetic field to zero, we compute the rotation-induced Rossby-mode frequency shifts $\delta\omega_{\rm rot}(t)$ with the eigenvalue solver.  The computed  $m$-averaged rotation-induced frequency shifts,  $\overline{\delta\omega}_{\rm rot}(t)$, are shown in Fig.~\ref{fig:1}c.\footnote{The rotational frequency shifts can be understood with a simple approximation: 
$\delta\omega_{\rm rot} \approx m \langle\delta\Omega\rangle-2\langle\delta\Omega\rangle/(m+1) \approx m \langle\delta\Omega\rangle$  for sufficiently large $m$  \citep{Goddard2020A&A}. 
Here, $\langle\cdot\rangle$ denotes a suitable spatial average over the volume sampled by the mode.
Figure~\ref{fig:A1}b shows $\langle\Omega\rangle/2\pi$ averaged in the convection zone over latitudes below $25^\circ$; it changes by approximately   $0.50 \pm 0.06$~nHz from 2009 to 2014.
It is clear that the  temporal variations of $\overline{\delta\omega}_{\rm rot}$ (Fig.~\ref{fig:1}c) follow those of $\langle \Omega\rangle$ (Fig.~\ref{fig:A1}b).
\revision{Using GONG observations, \citet{Basu2019ApJ} found that the convection zone rotated faster on average at low latitudes during solar cycle~24 than during cycle~23, whereas it rotated more slowly at high latitudes. \citet{Goddard2020A&A} reached the same conclusions using SOHO/MDI and SDO/HMI observations.
} 
}
We find that the $m$-averaged rotation-induced and observed frequency shifts, $\overline{\delta\omega}_{\rm rot}(t)$ and $\overline{\delta\omega}_{\rm obs}(t)$, evolve largely in anti-phase, despite a long-term upward trend in the rotational contribution. Therefore, rotation alone fails to explain the observed Rossby-mode frequency variations.

\begin{figure}
    \centering
\includegraphics[width=0.98\linewidth]{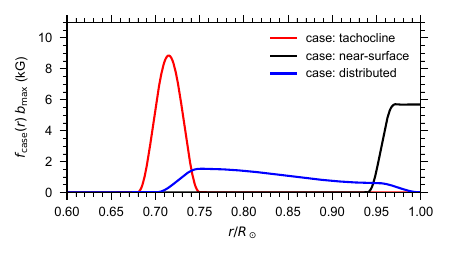}
    \caption{{{Three test cases of radial profiles of the dynamo's toroidal field.}
    The plotted quantity is $B_{\phi,\, \rm case}(r,\theta_{\rm max}, t_{\rm max})= f_{\rm case}(r)\, b_{\rm max}$ 
    , where $b_{\rm max}= b(\theta_{\rm max}, t_{\rm max})=1.9\times 10^{22}$~Mx/deg is evaluated at the   colatitude~$\theta_{\rm max}=83.5^\circ$ of active regions during the time $t_{\rm max}=2014$ of activity maximum (Fig.~\ref{fig:A3}). 
    The red curve shows the tachocline case, the black curve  the near-surface case, and the blue curve the distributed case. 
    }
    }
    \label{fig:2}
\end{figure}

Figure~\ref{fig:1}d shows that the residual frequency shift, $\overline{\delta\omega}_{\rm res}=\overline{\delta\omega}_{\rm obs}-\overline{\delta\omega}_{\rm rot}$, exhibits larger variations than the observed frequency shift. 
Furthermore, the residual frequency shift is always negative, with the maximum negative shift in frequency \(\overline{\delta\omega}_{\rm res}/2\pi=-18\pm 2 \,\mathrm{nHz}\) during the 2014 activity maximum.
In a uniformly rotating model, a large-scale toroidal magnetic field shifts Rossby-mode frequencies to more negative values along the fast magneto-Rossby branch \citep{Hide1966, Zaqarashvili2021SSRv}. This magnetic effect is the only remaining mechanism we have identified that could explain the residual frequency variations. We now test it numerically under solar conditions.

\section{Test
models of $B_\phi$ through the solar cycle
}\label{sec:field-models}

% The effect of a dynamo toroidal magnetic field $B_\phi$ on Rossby-mode frequencies exceeds that of a poloidal field by orders of magnitude. 
% The effect of a dynamo toroidal magnetic field $B_\phi$ on Rossby-mode frequencies exceeds that of a poloidal field by orders of magnitude:
\revision{The local dispersion relation of Rossby modes is predominantly sensitive to fields with a component along the longitudinal direction of propagation \citep{Hide1966}.} We therefore consider only the effect of toroidal fields $B_\phi$.
We examine three test dynamo  models, for which the axisymmetric toroidal field takes the separable form
\begin{equation}\label{eq:field-separable}
    B_{\phi,\mathrm{case}}(r,\theta,t)=f_\mathrm{case}(r)\,b(\theta,t),
\end{equation}
where `case' refers to either a tachocline-based model, a near-surface model, or a radially distributed model.
Each function $ f_\mathrm{case}(r)$ is normalised such that $\int f_\mathrm{case}(r)\, r \, {\rm d} r=1$ and is shown in Fig.~\ref{fig:2}. 
The tachocline-based model has a toroidal field concentrated in the region $0.68$\,--\,$0.75 R_\odot$, the near-surface model has a field concentrated in the near-surface shear layer ($r\geq 0.94 R_\odot$), and the distributed model has a field throughout the convection zone ($r>0.7 R_\odot$).\footnote{\revision{
For convenience, we choose the radial profile of $B_\phi$ in the distributed dynamo model to be a smoothed version of the easily accessible simulation results  of \citet[][their figure~8 giving the  square root of mean toroidal energy]{Brun2004ApJ}.
 }}
The function $b(\theta,t)$, adopted from \citet{Cloutier2023A&A}, quantifies the radially integrated magnetic reservoir in the solar interior (Fig.~\ref{fig:A3}). 
For the same function $b$, the models with localized fields require higher field strengths.
We calibrated all three models 
to be consistent with the evolution of magnetic flux emergence at the solar surface \citep{Cameron2018A&A}.  
The maximum field strengths are approximately 9, 6, and 2~kG for the tachocline-based, near-surface, and distributed dynamo models, respectively.
{The three test models are fully specified by the functions $f_{\rm case}$ and $b$ in Eq.~\eqref{eq:field-separable}. Although these models do not cover all possible field configurations, their distinct radial profiles allow us to assess the response of Rossby-mode frequencies to different radial profiles.}

 \begin{figure}
    \centering
\includegraphics[width=\linewidth]{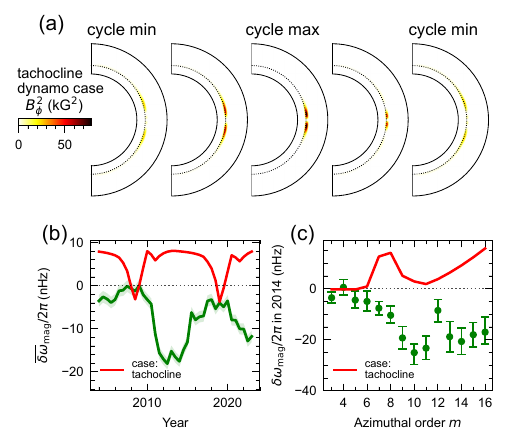}
    \caption{{{Rossby-mode frequency shifts implied by the tachocline-dynamo case (see Sect.~\ref{sec:field-models}).}
    {(a)}
    Squared toroidal field in the model at quarter-cycle intervals. 
    {(b)} Rossby-mode frequency shifts averaged over \(8 \leq m \leq 16\) for the dynamo model \(\overline{\delta\omega}_{\rm mag}(t)\) (red curve) and the observations corrected for rotation, \(\overline{\delta\omega}_{\rm res}(t)\) (green curve).
    {(c)}
    Dependence of the Rossby-mode frequency shifts on azimuthal order $m$ at cycle maximum for the dynamo model  (red curve) and the corresponding observations corrected for rotation (green data points). 
    }
    }
    \label{fig:3}
\end{figure}

\section{Confronting models of $B_\phi$ with the observations}\label{sec:confronting}
Can any of the three models of $B_\phi$ explain the observations corrected for rotation?
For each toroidal-field model, we use the MHD eigenvalue solver to compute ${\delta\omega}_{\rm mag}(t)$ for each $m$ at each time $t$. 
The background differential rotation is fixed to its average over the years 2010-2025 (Fig.~\ref{fig:A1}a).

We first test the tachocline-based model, whose field evolution is shown in Fig.~\ref{fig:3}a. 
This toroidal-field model produces $m$-averaged Rossby-mode frequency shifts $\overline{\delta\omega}_{\rm mag}(t)$ that vary in anti-phase with the observed residual shifts $\overline{\delta\omega}_{\rm res}(t)$ over the solar cycle (Fig.~\ref{fig:3}b).
The frequency shifts ${\delta\omega}_{\rm mag}$ induced by this model \revision{are positive and} inconsistent with the observed residual shifts ${\delta\omega}_{\rm res}$ across azimuthal orders $m$ (Fig.~\ref{fig:3}c).

\revision{As shown in Fig.~\ref{fig:A4}, for $m\leq 9$, the near-surface toroidal field model implies Rossby-mode frequency shifts ${\delta\omega}_{\rm mag}$ that are compatible with the observed residuals ${\delta\omega}_{\rm res}$.  However, the strong near-surface field produces frequency
shifts of opposite sign to the observed residuals for $m \geq 12$. 
}

\begin{figure}
    \centering
\includegraphics[width=\linewidth]{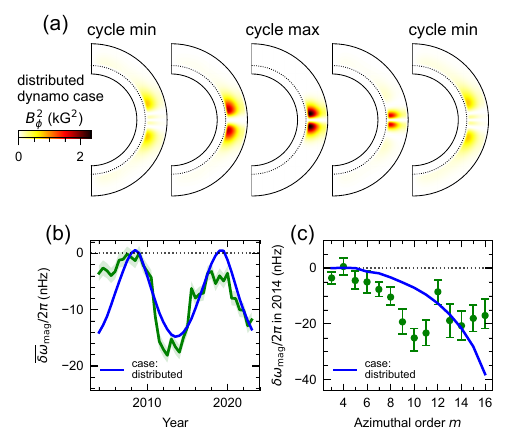}
    \caption{{Rossby-mode frequency shifts implied by the distributed-dynamo case (see Sect.~\ref{sec:field-models}).}
    All panels follow the same layout and notations as  in Fig.~\ref{fig:3}. }
    \label{fig:4}
\end{figure}

The distributed dynamo model yields an $m$-averaged Rossby-mode frequency shift  $\overline{\delta\omega}_{\rm mag}(t)$ that is  in phase with and comparable in amplitude to the observed residuals $\overline{\delta\omega}_{\rm res}(t)$ (Fig.~\ref{fig:4}b). 
This toroidal-field model produces the largest negative frequency shift $\overline{\delta\omega}_{\rm mag}/2\pi=-16$~nHz at the activity cycle maximum. 
The induced frequency shifts ${\delta\omega}_{\rm mag}$ have the same sign as the observed residuals ${\delta\omega}_{\rm res}$ (Fig.~\ref{fig:4}c).
 However, the implied frequency shifts vary more steeply with $m$ than observed. 
This discrepancy might be resolved by adjusting the magnetic diffusivity, which damps magnetic-field oscillations more strongly at higher azimuthal orders.
Overall, the agreement with the data is remarkable \revision{given
that we did not tune the profile to fit the data}.

To investigate why different radial profiles of the field might produce very different frequency shifts, we first examine how $\delta\omega_{\rm mag}$ changes as we scale \( B_{\phi,{\rm case}}\) from Eq.~\eqref{eq:field-separable} to \( \lambda B_{\phi,{\rm case}}\), with the scaling parameter \(\lambda\) ranging from 0 to 3. Using the eigenvalue solver, we find that  $\delta\omega_{\rm mag} \propto \lambda^2$ in the limit  $\lambda \rightarrow 0$, as expected from the quadratic dependence of the Lorentz force on magnetic-field strength \citep[e.g.][]{Hide1966}. For the mode $m=14$ and the time of activity maximum, this quadratic relation holds up to \(\lambda \approx 0.1\), \(0.3\), and \(1.4\) for the tachocline-based, near-surface, and distributed dynamo models, respectively (Fig.~\ref{fig:A5}).
\revision{For the unscaled ($\lambda=1$) distributed-field and tachocline-based dynamo models, the weak-field approximation holds qualitatively}, allowing an asymptotic analysis.
The unscaled near-surface dynamo model falls outside of the range of validity of this approximation, so the frequency shifts must be computed using the full numerical treatment described above.

In the weak-field limit, $\delta\omega_{\rm mag}$ is related to $B_\phi^2$ via spatial kernels $K$ such that $\delta\omega_{\rm mag} = \int K B_\phi^2\ r\, {\rm d}r\, {\rm d}\theta$. The computation of the kernels is described in Appendix~\ref{Appendix:kernels}. We find that at low latitudes ($| \theta-90^\circ|\lesssim 25^\circ$) the kernels are negative in the lower convection zone ($0.75$\,--\,$0.85R_\odot$) and near the surface  (above $0.92R_\odot$); see Fig.~\ref{fig:B1}. Thus, weak toroidal fields placed in these regions would produce Rossby-mode frequency shifts with the same sign as the observed residuals. In contrast, weak fields at the base of the convection zone in the range $0.7$\,--\,$0.75 R_\odot$ cause positive frequency shifts due to the influence of critical layers.  
This response cannot be captured by models of fast magneto-Rossby modes under uniform rotation. Therefore, numerical modelling  is essential even in the weak-field limit.

\revision{
Following an astute suggestion from the referee,  we test a dynamo variant  in
which the toroidal field shifts radially over the
solar cycle, in the spirit of \citet{Brun2022ApJ}.
In this model, 
\begin{equation}\label{eq:moving_tac}
B_\phi (r, \theta, t)= f(r- d  (t))\ b(\theta, t),
\end{equation}
where $f(r)$ is the same radial profile as in the tachocline model shown in Fig.~\ref{fig:2}  (red curve) and $d  (t)= -0.05\,R_\odot \sin^2\!\left[\pi(t-t_{\rm max})/11 \, \rm yr\right]$ is the inward displacement of $B_\phi$ for smaller field strengths.
The resulting Rossby-mode frequency shifts, computed with the MHD solver, are anti-correlated with the observed  residual frequency shifts and remain inconsistent with the observations (Fig.~\ref{fig:A6}). }

\section{Conclusion}

Numerical calculations demonstrate that the frequencies of solar Rossby modes are highly sensitive to the \revision{to the radial profile of the toroidal magnetic field in the convection zone}.
Once corrected for  changes in solar rotation, the observed solar-cycle variations of the frequencies of just a handful of global Rossby modes challenge tachocline-based dynamo models and favour dynamo models  in which the toroidal field is distributed throughout the bulk of the convection zone. \revision{Future work should explore a broader range of physically plausible magnetic field configurations, including those derived directly from self-consistent dynamo simulations,} and incorporate observational constraints from other families of solar inertial modes.

\section*{Data Availability}
The solar-cycle variations of the inertial-mode frequencies extracted from the GONG observations are available at \url{https://doi.org/10.17617/3.S5TXER}  \citep{Lekshmi2026}, the time-varying  internal differential rotation from SDO/HMI and SOHO/MDI at \url{http://jsoc.stanford.edu} \citep{Larson2018SoPh}, and monthly sunspot numbers at \url{https://www.sidc.be/SILSO/datafiles}.

% \begin{acknowledgements}
% {Author contributions:}
%  Both authors designed the research. S.~M. implemented the equations in \texttt{Dedalus} and performed the computations.  Both authors analyzed the results and wrote the manuscript.
% We thank Robert~Cameron and  Zhi-Chao~Liang for very useful discussions, as well as Aaron Birch for very valuable assistance with the numerical implementation of the eigenvalue solver in the \texttt{Dedalus} framework \citep{Burns2020PRR}. 
% We also thank anonymous referees for helpful comments.
% S.~M. is a member of the International Max Planck Research School for Solar System Science at the University of G{\"o}ttingen and TU Braunschweig. This work utilizes data from GONG, operated by the NSF National Solar Observatory, and data from HMI aboard NASA’s Solar Dynamics Observatory. All computations were carried out on the Swan computational cluster funded by the Max Planck Society.
% L.~G. acknowledges continued support from the Max Planck Society and from the European Research Council through Synergy Grant WHOLESUN no.~810218 and Advanced Grant INSIDE no.~101268361. Partial funding was provided by Tamkeen under the NYUAD Research Institute grant CG014. 
% This work is supported in part by the International Space Science Institute through the International Team 25-637 on the topic ``Global Inertial Modes: Bridging Solar and Stellar Physics.''  
% \end{acknowledgements}

\bibliographystyle{aa}
\bibliography{ref}

% \tableofcontents

\begin{appendix}
\onecolumn
\section{Additional figures}
 
\begin{figure*}[ht!]
    \centering
\includegraphics[width=0.97\linewidth]{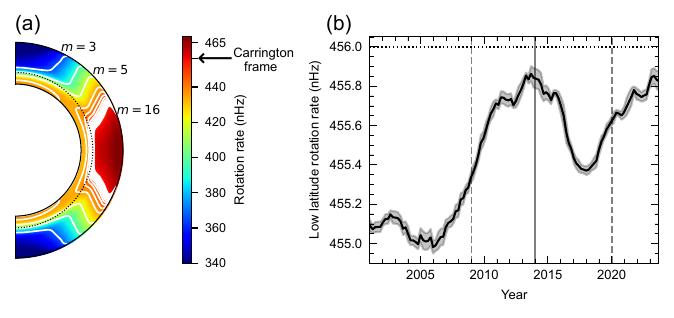}
    \caption{
    {Rotation rate inside the Sun measured by acoustic-mode helioseismology.} 
    {(a)}
     Profile of solar differential rotation averaged over 2010-2025 \citep{Larson2018SoPh}. The arrow on the color bar marks the Carrington rotation rate of $456$~nHz. The white contours indicate the critical layers of Rossby modes with azimuthal orders $3 \leq m \leq 16$, i.e., the locations where a mode's phase speed matches the local rotation rate. The critical layers shift to lower latitudes as $m$ increases. 
    {(b)}
    Temporal variation of the solar rotation rate in the convection zone, averaged over latitudes within $25^\circ$ of the equator.
    A one-year running mean is applied to the data. The horizontal dotted line denotes the Carrington rotation rate. The vertical solid line marks the sunspot maximum in 2014, whereas the vertical dashed lines denote the sunspot minima in 2009 and 2020. 
%     \revision{Using GONG observations, \citet{Basu2019ApJ} found that the convection zone rotated faster on average at low latitudes during solar cycle~24 than during cycle~23, whereas it rotated more slowly at high latitudes. \citet{Goddard2020A&A} reached the same conclusions using SOHO/MDI and SDO/HMI observations.
% } 
     }   
    \label{fig:A1}
\end{figure*}

\begin{figure*}
    \centering
    \includegraphics[width=0.6\linewidth]{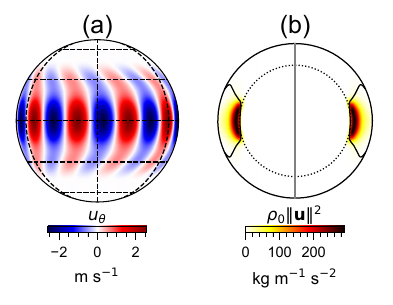}
    \caption{ 
     {(a)}
     Velocity eigenfunction  of the \(m=10\) Rossby mode normalized to the observed amplitude, using the eigenvalue solver in the non-magnetic case.
    {(b)}
    Kinetic energy density $\rho_0 \|\bm u\|^2$ of the mode in the meridional plane. The vertical line indicates the rotation axis, and the dotted circle marks the base of the solar convection zone. The solid black contour denotes the critical layer.
    }   \label{fig:A2}
\end{figure*}
\twocolumn

\begin{figure*}
    \centering
    \includegraphics[width=0.75\linewidth]{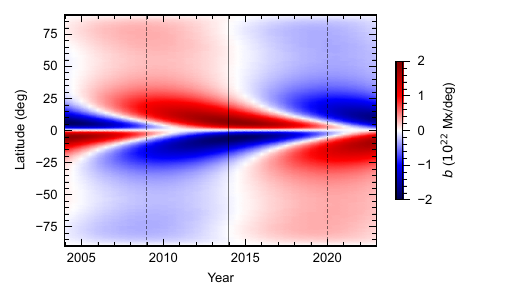}
    \caption{Radially integrated toroidal flux, $b(\theta, t)=\int B_\phi(r,\theta, t)\,r\,\mathrm{d}r$, from the reference model of \citet{Cloutier2023A&A}, shown as a function of latitude and time. The function $b(\theta, t)$ specifies the time-dependent latitudinal profile of the three toroidal-field models through Eq.~\eqref{eq:field-separable}. The time coordinate is scaled to match the solar cycle minimum in 2009 and the cycle maximum in 2014. We apply a four-year moving average to the data before solving the MHD eigenvalue problem, for comparison with the measurements of \citet{Lekshmi2026}. }
    \label{fig:A3}
\end{figure*}

\begin{figure*}
    \centering
\includegraphics[width=0.8\linewidth]{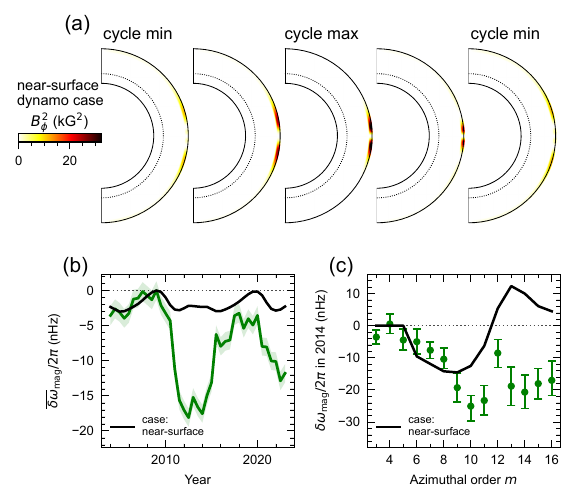}
    \caption{{{Rossby-mode frequency shifts implied by the near-surface dynamo case (see Sect.~\ref{sec:field-models}).}
    All panels follow the same layout and notations as in Fig.~\ref{fig:3}. }
    }
    \label{fig:A4}
\end{figure*}

% \begin{figure*}
%     \centering
% \includegraphics[width=\linewidth]{plots/figD5.pdf}
%     \caption{{Response of $|\delta\omega_{\rm mag}|$ for the $m=14$ Rossby mode to a toroidal field $\lambda B_{\phi, \rm case}$ at solar maximum.} The response is plotted as a function of the scaling parameter $\lambda$  for the tachocline-based (panel a), near-surface (panel b), and radially distributed (panel c) dynamo cases (see Sect.~\ref{sec:field-models}).  The dashed lines show a  $\lambda^2$ scaling, which holds approximately up to the values of $\lambda$ indicated with vertical dotted lines. For the near-surface model, $\delta\omega_{\rm mag}$ changes sign near $\lambda=0.5$.
%     }
%     \label{fig:A5}
% \end{figure*}

\begin{figure*}
    \centering
\includegraphics[width=\linewidth]{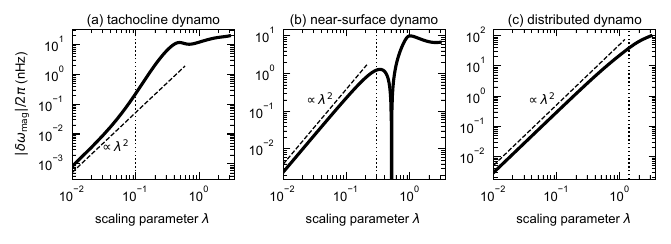}
    \caption{{Response of $|\delta\omega_{\rm mag}|$ for the $m=14$ Rossby mode to a toroidal field $\lambda B_{\phi, \rm case}$ at solar maximum.} The response is plotted as a function of the scaling parameter $\lambda$  for the tachocline-based (panel a), near-surface (panel b), and radially distributed (panel c) dynamo cases (see Sect.~\ref{sec:field-models}).  The dashed lines show a  $\lambda^2$ scaling, which holds approximately up to the values of $\lambda$ indicated with vertical dotted lines. For the near-surface model, $\delta\omega_{\rm mag}$ changes sign near $\lambda=0.5$.
    }
    \label{fig:A5}
\end{figure*}

\begin{figure*}
    \centering
\includegraphics[width=0.9\linewidth]{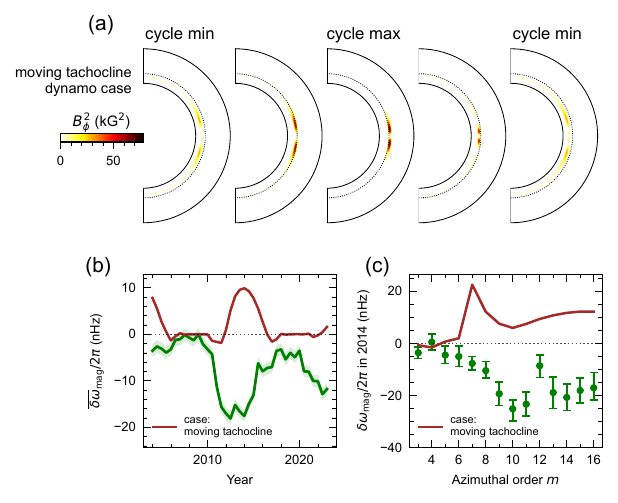}
    \caption{\revision{Rossby-mode frequency shifts for the $B_\phi$ model  given by Eq.~\eqref{eq:moving_tac}. 
    All panels follow the same layout and notations as in Fig.~\ref{fig:3}. }
    }
    \label{fig:A6}
\end{figure*}

\FloatBarrier

%  % Put the final plot above two-column text on the same page.
% \twocolumn[{%
%     \begin{minipage}{\textwidth}
%         \centering
%         \includegraphics[width=\linewidth]{plots/figA5.pdf}
%         \captionof{figure}{%
%             {Response of $|\delta\omega_{\rm mag}|$ for the $m=14$ Rossby mode to a toroidal field $\lambda B_{\phi, \rm case}$ at solar maximum.} The response is plotted as a function of the scaling parameter $\lambda$  for the tachocline-based (panel a), near-surface (panel b), and radially distributed (panel c) dynamo cases (see Sect.~\ref{sec:field-models}).  The dashed lines show a  $\lambda^2$ scaling, which holds approximately up to the values of $\lambda$ indicated with vertical dotted lines. %For the near-surface model, $\delta\omega_{\rm mag}$ changes sign near $\lambda=0.5$.
%             \revision{Green coloured lines denote $\delta\omega_{\rm mag}<0$, while brown coloured lines denote $\delta\omega_{\rm mag}>0$. }
%         }
%         \label{fig:A5}
%     \end{minipage}
%     \vspace{0.8cm}
% }]

\section{MHD eigenvalue solver}\label{Appendix:solver}

We formulate the MHD eigenvalue problem for linear oscillations in a spherical shell,
in the presence of differential rotation and an imposed magnetic field.
We work in a Carrington frame rotating at $\Omega_0/2\pi=456\, \rm nHz$. In this frame,  the coordinates are radius  $r$, colatitude $\theta$, and longitude $\phi$. The base flow $\mathbf{v}_0 = (\Omega(r,\theta)-\Omega_0)r\sin \theta \,\bm{\hat{\phi}}$ is set by the solar differential rotation rate $\Omega(r, \theta)$ \citep{Larson2018SoPh}, and the axisymmetric background magnetic field is denoted by $\mathbf{B}_0(r,\theta)$.   The oscillations in  velocity, 
%$\mathbf{u} = u_r \mathbf{\hat{r}} + u_\theta \bm{\hat{\theta}} + u_\phi \bm{\hat{\phi}}$
$\mathbf{u} = (u_r , u_\theta , u_\phi )$, pressure, $p_1$, entropy, $s_1$, and magnetic field, 
$\mathbf{b} = (b_r , b_\theta , b_\phi )$,
%$\mathbf{b} = b_r \mathbf{\hat{r}} + b_\theta \bm{\hat{\theta}} + b_\phi \bm{\hat{\phi}}$  
satisfy
\begin{align}\label{eq:NS-linear}
    & \frac{\partial \mathbf{u}}{\partial \tau}  + \mathbf{v}_0\bm{\cdot}\bm{\nabla} \mathbf{u}+\mathbf{u}\bm{\cdot}\bm{\nabla}\mathbf{v}_0 +2 {\Omega}_0 \mathbf{\hat{z}} \times \mathbf{u}
    \notag \\ &  \hspace{0.8cm}  
    +\bm{\nabla}\left( \frac{p_1}{\rho_0} \right) - \frac{s_1}{c_{\rm p}} {g} \mathbf{\hat{r}}  
    - \frac{1}{\rho_0}\bm{\nabla}\bm{\cdot}(\rho_0\nu \mathsf{S}( \mathbf{u})) 
\notag \\
     &  \hspace{1.5cm} 
    = \frac{1}{4\pi\rho_0} \left[(\bm{\nabla} \times \mathbf{B}_0)\times  \mathbf{b}+ (\bm{\nabla} \times \mathbf{b})\times  \mathbf{B}_0\right],
\\ &
\label{eq:energy-linear}
    \frac{\partial s_1}{\partial \tau} + \mathbf{v}_0\bm{\cdot}\bm{\nabla} s_1 + \mathbf{u}\bm{\cdot} \bm{\nabla} s_0 - \frac{1}{\rho_0 T_0}\bm{\nabla} \bm{\cdot} (\rho_0 T_0 \kappa \bm{\nabla} s_1) 
\notag \\     &  \hspace{1.5cm} 
=\frac{\eta}{2\pi\rho_0 T_0} (\bm{\nabla}\times \mathbf{B}_0)\bm{\cdot}(\bm{\nabla}\times \mathbf{b}), 
\\ &
\label{eq:induction-linear}
    \frac{\partial \mathbf{b}}{\partial \tau} = -\bm{\nabla} \times( \eta \bm{\nabla} \times \mathbf{b} )+ \bm{\nabla} \times (\mathbf{v}_0 \times \mathbf{b}+\mathbf{u} \times \mathbf{B}_0),
\end{align}
together with the anelastic approximation, $\bm{\nabla} \bm{\cdot} (\rho_0 \mathbf{u})=0$, which yields inertial-mode frequencies correct to $0.1$~nHz \citep{Mukhopadhyay2025A&A}. We also enforce the divergence-free constraint on the magnetic perturbations, $\bm{\nabla} \bm{\cdot}  \mathbf{b}=0$. Above, $\tau$ denotes the oscillation time, $\hat{\textbf{z}}$ is the unit vector along the rotation axis, and $\mathsf{S}(\mathbf{u})
= \bm{\nabla} \mathbf{u}+\bm{\nabla}\mathbf{u}^T-(2/3) (\bm{\nabla}\bm{\cdot}\mathbf{u})\textbf{I}$ denotes the strain-rate tensor. We adopt the background stratification of pressure $p_0$,  density $\rho_0$, and temperature $T_0$ from the standard solar Model~S \citep{Christensen-Dalsgaard1996Sci}. The gravitational acceleration $g$ is obtained from the hydrostatic balance. The specific heat at constant pressure is denoted by $c_{\rm p}$.
The inertial eigenmodes are solved over a domain that includes the solar convection zone (CZ) and the upper radiative zone (RZ).
We consider a very slightly subadiabatic background in the CZ, as suggested by previous numerical studies \citep[e.g.][]{Kapyla2017ApJ, Hotta2022ApJ, Bekki2024A&A}. 
The superadiabaticity $\delta=-H_{\rm p} c_{\rm p}^{-1}(\partial s_0/\partial r)$ is related to the pressure scale height $H_{\rm p}$ and the radial entropy gradient ${\partial s_0}/{\partial r}$, which is taken as the smooth step function 
\begin{equation}\label{eq:delta}
     \frac{\partial s_0}{\partial r} \approx a_\textrm{CZ} +  a_\textrm{RZ}  \left[ \frac{1}{2}- \frac{1}{2}{\rm erf} \left( \frac{r-r_{\delta }}{d_{\delta}} \right) \right] \rm   ,
\end{equation}
where $a_{\rm RZ}= 1.32\times 10^{-2}$ erg g$^{-1}$ K$^{-1}$ cm$^{-1}$, $a_{\rm CZ}= 3.06\times 10^{-8}$ erg g$^{-1}$ K$^{-1}$ cm$^{-1}$, $r_\delta= 0.61 R_\odot$, and $d_\delta=0.035 R_\odot$. With this choice, the superadiabaticity matches that from Model~S in the deep RZ.  In the lower part of the CZ, the superadiabaticity  is within the range $-5\times 10^{-7}\lesssim\delta \lesssim -3\times 10^{-7}$, as constrained by inertial-mode observations \citep{Gizon2021A&A, Bekki2024A&A}. The uppermost part of the CZ is considered almost adiabatic with $|\delta|\lesssim 10^{-7}$. The latitudinal entropy gradient $\partial_\theta s_0(r,\theta)$ is computed from the  thermal wind balance using the observed solar differential rotation as input \citep[e.g.][]{Rempel2005ApJ}.
We consider radially varying diffusivities \citep[e.g.][]{Nandy2002Sci} with profiles given by 
\begin{equation}\label{eq:viscosity}
    \nu(r) = \nu_{\rm RZ} + \frac{(\nu_{\rm CZ}-\nu_{\rm  RZ})}{2}\left[1+  { \rm erf}\left(\frac{r-r_*}{d_* }\right)\right],
\end{equation}
where we use the transition radius $r_*=0.78R_\odot$ and width $d_*=0.08 R_\odot$. The quantities $\nu_{\rm CZ}$ and $\nu_{\rm RZ}$ denote the viscosity in the CZ and RZ, respectively. We use the same radial profile for the magnetic diffusivity $\eta$ and the thermal diffusivity $\kappa$, allowing only their values in the RZ and CZ to differ. For all computations, we set $\nu_{\rm CZ}=\kappa_{\rm CZ}=\eta_{\rm CZ}=7\times 10^{12}$ cm$^2$~s$^{-1}$ and $\nu_{\rm RZ}=\eta_{\rm RZ}=6\times 10^{9}$ cm$^2$~s$^{-1}$, while adopting a slightly higher thermal diffusivity in the RZ ($\kappa_{\rm RZ}=10^{10}$ cm$^2$~s$^{-1}$) to account for radiative diffusion, as in \citet{Mukhopadhyay2026A&A}.
The chosen diffusivity profiles decrease in the lower CZ, as expected from the higher density there. The diffusivities are close to the viscosity estimate from two-dimensional studies \citep[e.g.][]{Fournier2022A&A}, of the same order as the diffusivities in various studies \citep[e.g.][]{Munoz2011ApJ}, and also help reproduce the observed Rossby modes reasonably well (Fig.~\ref{fig:A2}). 
We neglect the perturbations induced by the magnetic field on the background stratification, as they do not significantly affect stellar Rossby modes \citep[e.g.][]{Asai2015MNRAS}.

 We consider stress-free, impenetrable boundary conditions at both radial boundaries, given by $\mathsf{S}_{r\theta} (\mathbf{u})= \mathsf{S}_{r\phi}(\mathbf{u})=0$ and $u_r=0$. We use a computational domain extending from $0.6 R_\odot$ to $0.985 R_\odot$, following \citet{Mukhopadhyay2026A&A}. We suppose zero flux of entropy across the boundaries, 
${\partial s_1}/{\partial r} =0$. We impose perfectly conducting boundary conditions on the magnetic perturbations by setting
$E_\theta =E_\phi= 0$ and $b_r =0$, 
where $\textbf{E} = -{\eta} \bm{\nabla} {\times} \mathbf{b}
+ \mathbf{u} {\times}\mathbf{B}_0 
+ \mathbf{v}_0\times\mathbf{b}$ is the electromotive force.

Adopting the wave Ansatz $\exp{(\ii m \phi -\ii \sigma \tau)}$ at fixed azimuthal wavenumber $m$, the above equations can be combined into a linear system of the form
\begin{equation}
   \mathcal{L}_m \mathbf{q} = \sigma \mathbf{q},  
\end{equation}
where $\mathbf{q}= [ u_r\ u_\theta\ u_\phi\ p_1\  s_1\ b_r\ b_\theta\ b_\phi]^T$  and $\mathcal{L}_m$ is a linear operator which depends on  $\mathbf{B}_0=B_\phi(r,\theta)\, \bm{\hat{\phi}}$. 
Together with the boundary conditions, this system defines an eigenvalue problem. The complex eigenfrequency $\sigma=\omega - \ii \gamma$ gives the mode frequency $\omega$ and damping rate $\gamma$.
%we solve the above linearized MHD equations with the specified boundary conditions for a given magnetic field profile $\mathbf{B}_0=B_\phi(r,\theta)\, \bm{\hat{\phi}}$. The eigenvalue problem can be expressed as \begin{equation}
%   \mathcal{L}_m \mathbf{q} = \sigma \mathbf{q},  
%\end{equation}
%where $\mathbf{q}= [ u_r\ u_\theta\ u_\phi\ p_1\  s_1\ b_r\ b_\theta\ b_\phi]^T$  and $\mathcal{L}_m$ denotes the linear wave operator at fixed $m$, which depends on  $B_\phi$. 
\revision{
Following \citet{Mukhopadhyay2025A&A}, we discretize the
linearized equations in the spherical-shell basis implemented in
\texttt{Dedalus} \citep{Burns2020PRR} and use its sparse shift-invert
solver to compute eigenmodes near a specified target eigenfrequency.}
The adopted numerical resolution consists of 64 latitudinal and 64 radial basis functions, ensuring that all resulting eigenmodes are resolved to a level significantly finer than observational constraints \citep[e.g.][]{Dey2026A&A}. 
\revision{We identify the Rossby modes in the nonmagnetic reference model by
comparing the computed frequencies and eigenfunctions with
observations \citep[e.g.][]{Lekshmi2026, Joshi2026}. The eigenfrequencies of these modes serve as search targets when computing the perturbed eigenmodes.}

\FloatBarrier

\section{Linear sensitivity kernels for $(B_\phi)^2$}\label{Appendix:kernels}

\begin{figure*}
    \centering
    \includegraphics[width=0.83\linewidth]{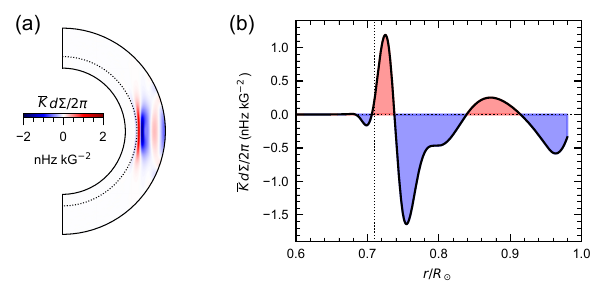}
    \caption{
    {Spatial sensitivity of Rossby-mode frequencies to $B_\phi^2$ in the weak-field limit.} 
    {(a)}~ Sensitivity kernel averaged over $8\leq m\leq 16$ and multiplied by the resolution element  ${\rm d}\Sigma = 0.001 \pi R_\odot^2$. In the weak field limit, 
only toroidal fields located in the regions where $\overline{K}<0$ contribute to frequency shifts that are in phase with the observations. The dotted semicircle indicates the base of the solar convection zone at $0.71 R_\odot$. 
  {(b)}~Radial cut through  $\overline{K} d\Sigma$ at the equator.   
    }   \label{fig:B1}
\end{figure*}

We compute the sensitivity kernels for the magnetic field using the method recently demonstrated for rotation kernels by \citet{Dey2026A&A}.
To study the effects of localized toroidal fields in the weak-field limit, we consider a narrow toroidal flux rope whose position can be varied within the solar interior.
For a flux rope at radius $r'$ and colatitude $\theta'$, we use 
\begin{equation}\label{eq:B_phi}
   { \mathbf{B}_0= \varepsilon\, G(r-r', \theta-\theta')\, \bm{\hat{\phi}}} ,
\end{equation}
\revision{where $G$ is a separable two-dimensional Gaussian of unit peak
amplitude centred at $(r',\theta')$, and $\varepsilon$ is the maximum
field strength. The standard deviations of $G^2$ in radius and
colatitude are $0.01\,R_\odot$ and $3^\circ R_\odot/r'$, respectively, such that
$\int G^2\,r\,{\rm d}r\,{\rm d}\theta\approx 0.001 \pi R_\odot^2$. } We choose the small value  $\varepsilon=0.1$~kG.
Using this field distribution  and the solar differential rotation averaged over 2010-2025 in Eqs.~\eqref{eq:NS-linear}\,--\,\eqref{eq:induction-linear}, we compute 
the corresponding Rossby-mode frequency $\omega_\varepsilon(r', \theta')$ using the eigenvalue solver. 
For small values of  $\varepsilon$, the frequency perturbation $(\omega_\varepsilon(r', \theta')-\omega_0)$ must scale like $\varepsilon^2$ due to the structure of the Lorentz force \citep{Hide1966}. 
Therefore the value of the spatial sensitivity kernel  for $B_\phi^2$ at position ($r'$, $\theta'$) is given by
\begin{equation}\label{eq:numerical_kernel}
    K (r', \theta')\, {\rm d} \Sigma \approx  (\omega_{\varepsilon} (r', \theta')-\omega_{0})/\varepsilon^2,
\end{equation}
 where d$\Sigma \equiv \int G^2\,  r\, {\rm d} r\, {\rm d} \theta \approx   0.001 \pi R_\odot^2$ is the area spanned by  $B_\phi^2$ in the flux rope. 
  This value of $\rm d \Sigma$ is small enough to resolve the kernels spatially, as demonstrated by resolution studies. 
To construct the full  kernel $K$, we vary the target position ($r'$, $\theta'$) throughout the computational domain on a grid with radial spacing of $0.01 R_\odot$ and latitudinal spacing $2^\circ$. 
Formally, the magnetic  perturbation to the frequency of mode $m$ that is  produced by  a general toroidal field  $B_\phi(r, \theta)$  can be written as
\begin{equation}\label{eq:kernel}
    \delta\omega_{\rm mag}
    = 
    \int_\Sigma K(r,\theta)\,
    B_\phi^2(r,\theta)\,
    r\,\mathrm{d}r\,\mathrm{d}\theta , \qquad (B_\phi \textrm{ small})
\end{equation}
where $K$ depends on $m$ and the integral is over the computational domain $\Sigma$. \revision{The weak-field approximation is valid only up to a certain
toroidal field strength. This limit varies among the models
because the spatial gradients of $B_\phi$ differ. In
Fig.~\ref{fig:A5}, we scale the magnetic field of each model
by a factor $\lambda$. The frequency shifts remain approximately
proportional to $B_\phi^2$ up to $\lambda \approx 0.1$, $0.3$,
and $1.4$ for the tachocline-based, near-surface, and distributed
dynamo models, respectively. Multiplying these factors by the peak field strengths given
in Sect.~\ref{sec:field-models} yields the corresponding
upper limits on $|B_\phi|$ of approximately $0.9$~kG,
$1.8$~kG, and $2.8$~kG.}

Figure~\ref{fig:B1} shows the sensitivity kernel \(\overline{K}\) averaged over azimuthal orders $8\leq m \leq 16$. 
The $m$-averaged sensitivity kernel has dominant sensitivity in the lower convection zone at low latitudes and oscillates in radius. Along the equator, the Lorentz force causes frequency perturbations approximately proportional to $\Re[u_\theta^*b_\theta B_\phi]$, where $u_\theta$ is the mode's colatitudinal velocity eigenfunction and $b_\theta$ is the associated magnetic-field perturbation (Appendix~\ref{Appendix:solver}). Consequently, the sign of the frequency shift caused by a field depends locally on the relative phase between \(u_\theta\) and \(b_\theta\). Further sign reversals occur near the critical layers \citep{Teruya2022FrASS} at the bottom and top  of the  convection zone (Fig.~\ref{fig:A1}a).

\section{Acknowledgements}
{Author contributions:}
 Both authors designed the research. S.~M. implemented the equations in \texttt{Dedalus} and performed the computations.  Both authors analyzed the results and wrote the manuscript.
We thank Robert~Cameron and  Zhi-Chao~Liang for very useful discussions, as well as Aaron Birch for very valuable assistance with the numerical implementation of the eigenvalue solver in the \texttt{Dedalus} framework \citep{Burns2020PRR}. 
We also thank anonymous referees for helpful comments.
S.~M. is a member of the International Max Planck Research School for Solar System Science at the University of G{\"o}ttingen and TU Braunschweig. This work utilizes data from GONG, operated by the NSF National Solar Observatory, and data from HMI aboard NASA’s Solar Dynamics Observatory. All computations were carried out on the Swan computational cluster funded by the Max Planck Society.
L.~G. acknowledges continued support from the Max Planck Society and from the European Research Council through Synergy Grant WHOLESUN no.~810218 and Advanced Grant INSIDE no.~101268361. Partial funding was provided by Tamkeen under the NYUAD Research Institute grant CG014. 
This work is supported in part by the International Space Science Institute through the International Team 25-637 on the topic ``Global Inertial Modes: Bridging Solar and Stellar Physics.''

\end{appendix}

\end{document}